\documentclass[12pt]{article}
\usepackage[utf8]{inputenc}

\usepackage[left=1in,right=1in,top=1in,bottom=1in]{geometry}
\usepackage{booktabs} 
\usepackage{authblk} 
\usepackage{graphicx} 
\usepackage{comment}
\usepackage{breakcites}
\usepackage[bookmarks=false]{hyperref}

\hypersetup{breaklinks=true}
\usepackage{amsmath}
\usepackage{amssymb}
\usepackage[dvipsnames,table]{xcolor}
\usepackage{lineno}
\usepackage{pdfpages}
\usepackage{tabularx}

\title{Quantifying political entropy across regime change: the case of contemporary Mexico (1946-2027)}

\author[1]{J.R. Nicolás-Carlock\footnote{Correspondence: jnicolas@unam.mx}}
\author[1]{D. Boyer}
\affil[1]{\normalsize Instituto de Física, Universidad Nacional Autónoma de México, Ciudad de México, 04510, México.}

\date{}

\begin{document}

\maketitle


\begin{abstract}

Political regime change is commonly described through institutional reforms, electoral outcomes, and categorical labels, yet these descriptions do not directly quantify how political power is redistributed across parties and territorial units through time. Here, we introduce an information-theoretic framework to characterize such political redistribution using Rényi entropy and Hill-number diversity. We analyze the political evolution of contemporary Mexico (1946-2027) using the annual distributions of the number of states and population share governed by each political party (subnational executive), together with complementary distributions of seats in the Senate and Chamber of Deputies (federal legislative). This entropy/diversity framework distinguishes party richness, overall balance, effective concentration, and dominance through different Rényi orders. The results recover a clear sequence of macroscopic political configurations associated with historical Mexico's regimes, from the hegemonic party, through pluralism, to the dominant party regime. Furthermore, legislative diversity generally precedes and exceeds subnational executive diversity, except during abrupt political control changes, revealing different temporal scales of political opening across institutions. Furthermore, an exploratory correlation analysis reveals that federal legislative entropy is more closely associated with electoral democracy measures, whereas subnational executive entropy exhibits a stronger association with the lethality of non-state armed conflicts. These findings show that political transitions can be represented as changes in probability distributions rather than only as discrete regime labels. Overall, the Rényi-based political entropy framework provides a compact multiscale description that complements existing complex systems approaches to political dynamics. 

\end{abstract}

\section*{Introduction}

Political regimes are complex dynamical systems whose macroscopic organization emerges from the interaction of multiple political actors, social groups and institutions, under specific electoral rules across territorial units \cite{siegenfeld2022developments, wiesner2025political, vivo2025complex}. Such political systems can remain comparatively persistent for long periods, respond to recurrent perturbations such as elections and institutional reforms, and undergo substantial reorganizations in which previously dominant political actors lose influence while new configurations of political competition emerge \cite{wiesner2025political}. From this perspective, questions concerning political stability and regime change are naturally related to concepts that are central to complex systems theory, including heterogeneity, feedback, nonlinearity, resilience, multiscale organization, and transitions between macroscopic configurations \cite{eliassi2020science, wiesner2025political}. Consequently, complex systems approaches to democracy have emphasized that stability should not be understood simply as the persistence of a particular political actor, but rather in terms of the response of an institutional system to perturbations and the feedback processes capable of maintaining or transforming its organization \cite{wiesner2018stability, eliassi2020science, hebert2025governance}.

This perspective has motivated quantitative approaches to democracy and political systems. For example, multiscale methods have been used to study electoral representation and electoral instability \cite{siegenfeld2022developments}, statistical physics approaches have been used to model opinion formation, polarization and electoral outcomes \cite{caldarelli2026physics, starnini2026opinion}, while high-dimensional political datasets have made it possible to investigate regime structure and dynamics beyond categorical labels without assuming that all institutional characteristics can be adequately collapsed into a single variable \cite{wiesner2024, pirker2025, uhlig2026critical}. In particular, electoral regimes contain relevant dimensions that may be obscured by aggregate indices, specifically, electoral capability and civil liberties can display different relationships across regions of political-regime space \cite{wiesner2024}. Even more, regime evolution can be represented as motion over a low-dimensional manifold with distinct dynamical behaviors associated with regime type, including its relation with internal conflict and violence \cite{pirker2025}. 

Noteworthy, the relationship between political regime dynamics and violence has been extensively discussed in political science, particularly in the context of the higher propensity for internal armed conflict in intermediate and transitional political regimes \cite{hegre2001toward, jones2018there}. Although the generality of this relationship remains debated, recent complexity-based results suggest that conflict propensity is associated not only with regime type but also with the dynamical behavior of political regimes \cite{pirker2025}. For example, in the particular case of Mexico, the redistribution of political power associated with democratization and subnational party alternation has been identified as a relevant factor in the onset and escalation of organized criminal violence \cite{rios2015government, trejo2018did, Trejo_Ley_2020}. These findings motivate the study of the distribution of political control as a complementary observable for understanding the relationship between political change and violence.

Complexity-based approaches been used in the study of legal systems viewed as the aggregation of heterogeneous interacting components, including institutions, rules, judicial decisions, political and legal actors, that exhibit network structure, feedback, path dependence, and emergent collective behavior \cite{vivo2025complex}. Similarly, governance has recently been modeled as a networked decision-making problem in which overlapping groups process information to solve interdependent constraints \cite{hebert2025governance}. These approaches share a common premise: institutional systems are organized across several interconnected levels, and macroscopic properties of governance and regime change cannot necessarily be inferred from a single component in isolation. An important challenge is therefore to identify macroscopic observables capable of summarizing political organization while retaining information about the underlying distribution of political power. Information theory provides a natural framework for this purpose \cite{ladyman2013complex, VARLEY20251, yukalov2023selected, taagepera2007predicting}. 

In this article, considering a sociopolitical system formed by a finite and fixed number of territorial units and associated populations governed by a finite and possibly varying number of political groups, we propose that political control may be represented and quantified through probability distributions describing either the fraction of territorial units or the fraction of the population governed by each party. Here, the information-theoretic entropy of these distributions quantifies their heterogeneity: concentrated distributions correspond to low entropy, whereas more evenly distributed political control produces higher entropy. In this framework, Rényi entropy is particularly useful because of the different orders that control the relative contribution of large and small components of the distribution \cite{renyi1961measures}. Furthermore, its exponential gives the corresponding Hill-number diversity \cite{Hill1973Diversity}, connecting the information-theoretic formulation with established measures of political competition such as the Laakso-Taagepera effective number of parties \cite{laakso1979effective}, and producing context-based descriptions of party richness, overall balance, concentration, and dominance \cite{Hill1973Diversity, keylock2005simpson, jost2006entropy, Leinster2021}.

Contemporary Mexico (1946-2027) provides a particularly useful case for examining these dynamics because of its recent political history in which the country underwent a major regime change, from the hegemonic party period during most of the 20th century, through the multi-party pluralistic period at the turn of the 21st century, to the recently new dominant party configuration. Here, we quantify this long redistribution of political power by constructing annual political distributions based on two complementary dimensions of subnational executive power, namely, the fraction of the 32 states governed by each political party and the corresponding fraction of the national population living under those governments. These distributions are compared with analogous distributions for the Senate and Chamber of Deputies, providing an institutional comparison between subnational executive and federal legislative political diversification. The data reconstruct historical state-level governing parties, population shares, and congressional composition. 

Our analysis addresses four related questions. First, how does the distribution of political power evolve as a political system moves from hegemony to pluralism and subsequently toward a new configuration of party dominance? Second, what information is gained by considering the complete Rényi spectrum rather than only party richness or the conventional effective number of parties? Third, do different institutional dimensions (subnational executive or federal legislative) display the same chronology of political diversification? Fourth, can political entropy capture complementary aspects of sociopolitical dynamics through its association with electoral democracy and organized violence? These questions are addressed under our political entropy framework based on Rényi entropy and Hill-number diversity, complemented by an exploratory analysis of correlations with empirical indicators of electoral democracy and violence. Rather than defining political regimes exclusively through discrete labels, this approach represents regime change as the evolution and reorganization of probability distributions and provides a description that connects state-level political turnovers with changes in the macroscopic organization of the political system.

\section*{Methods}

\subsection*{Political entropy}

Let us consider a socio-spatial system with a total population, $S(t)$, that is partitioned into $N$ territorial units (e.g. states or departments), each governed at time $t$ by one of $R(t)$ political groups or parties. In this system, the number of territorial units, $n_i(t)$, with corresponding associated population, $s_i(t)$, living under the government of the $i$-th party define two probability mass functions, namely, the distributions of number of states per party, $p^{(n)}(t)=\{p_i^{(n)}(t);i=1,2,...R\}$, where $p_i^{(n)}(t)=n_i(t)/N$, with $\sum_{i=1}^R p_i^{(n)}(t)=1$; and population share per party, $p^{(s)}(t)=\{p_i^{(s)}(t);i=1,2,...R\}$, where $p_i^{(s)}(t)=s_i(t)/S(t)$ is constructed by aggregating over the corresponding territorial-level populations per party, $s_i(t)=\sum_{j=1}^Rs[n_j(t)]\delta_{ij}$, and ensuring that the normalization condition is satisfied for each year, $\sum_{i=1}^R p_i^{(s)}(t)=1$. The variables, $n_i(t)$ and $s_i(t)$, allow us to capture two complementary dimensions of political structure, namely, territorial control \textit{via} the number of states distribution, and population representation \textit{via} the population share distribution. 

From the previous, the \textsl{political entropy} of the system, $H(t)$, is defined as the information-theoretic entropy of political power associated with the distributions of territorial control and population share per party across time. Formally, this is quantified using the R\'enyi entropy of order $\alpha$ \cite{renyi1961measures}, given by,

\begin{align}
    H_\alpha(t) = \frac{1}{1-\alpha}\log\Biggl[\sum_{i=1}^R p_i(t)^\alpha\Biggr],
    \label{eq:entropy}
\end{align}

\noindent where $p_i(t)$ represents an element from either the distribution of number of states, $p_i^{(n)}(t)$, or population share, $p_i^{(s)}(t)$, both satisfying that $\sum_{i=1}^{R}p_i(t)=1$. 

Under this definition, for a fixed value of $\alpha$ and as a function of time, we have that low entropy ($H_\alpha(t)\to0$) indicates that one party dominates most territorial units or governs most of the population, reflecting hegemonic or dominant political control; while high entropy indicates that several parties share power more evenly, reflecting political diversity or pluralism. Here, the maximum entropy is achieved if all the probabilities are equal, that is $H_\alpha(t)=\log R$, when $p_i(t)=1/R$. Setting $\alpha=0$ provides the maximum entropy given by $H_0=\log R$ independently of the distribution, where $R$ is the number of political groups with nonzero probability; for $\alpha\to1$, we have the well-known Shannon entropy, $H_1= -\sum_{i=1}^R p_i\log(p_i)$; for $\alpha=2$, we have the so-called collision entropy, $H_2= -\log(\sum_{i=1}^R p_i^2)$; and for $\alpha\to\infty$, we have the minimum entropy, $H_\infty=-\log(\max p_i)$. For a fixed time $t$, these entropies satisfy $H_0\geq H_1 \geq H_2 \geq H_\infty$, where the equality holds when the distribution is uniform.

\subsection*{Political diversity}

In political science, the Taagepera-Laakso index is a well-known diversity measure that quantifies the \textsl{effective number of parties} \cite{laakso1979effective}. It is given by, $\lambda_T= 1/\sum_{i=1}^R p_i^2$, where $R$ is the number of parties, and $p_i$ is the fraction of seats in a parliament or vote-shares in an election of the $i$-th party \cite{taagepera2007predicting}. For such index, $\lambda_T=R$ only if $p_i=1/R$ (evenly distribution), otherwise, $\lambda_T<R$ (asymmetric preference). 

The Taagepera-Laakso index\footnote{The Taagepera-Laakso index is also known in economics as the Herfindahl–Hirschman index (market competition), in ecology as the Simpson index (effective number of species), and in quantum physics is related to the Inverse Participation Ratio (wave function localization).} is directly recovered from the R\'enyi entropy given by Eq. \ref{eq:entropy} by considering $\lambda_T=\exp(H_{\alpha})$, with $\alpha=2$. In fact, the R\'enyi entropy is related to a broader class of diversity measures also known as Hill numbers \cite{Hill1973Diversity, keylock2005simpson, jost2006entropy, Leinster2021}. In our political entropy framework, these numbers define the political diversity of the system, $\lambda_\alpha$, and are given by,

\begin{align}
    \lambda_\alpha(t) = \exp[H_\alpha(t)] = \Biggl[\sum_{i=1}^R p_i(t)^\alpha\Biggr]^{1/(1-\alpha)},
    \label{eq:diversity}
\end{align}

\noindent where $p_i(t)$ represents again an element from either the distribution of number of states, $p_i^{(n)}(t)$, or population share, $p_i^{(s)}(t)$. The behavior of the diversity, $\lambda_\alpha(t)$, as a function of time is equivalent to that of the entropy, $H_\alpha(t)$. Low diversity ($\lambda_\alpha\to 1$) implies one dominant group or non-existent political competition, while high diversity ($\lambda_\alpha\to R$) implies effective political diversity and heterogeneity, several parties sharing power more evenly, and political competition. Furthermore, the diversity conveys context-based information depending on the value of $\alpha$ (see Table \ref{tab:entropies}): for $\alpha=0$, we have the real number of parties or richness given by $\lambda_0=R$, where $R$ is the number of political groups with nonzero probability; for $\alpha=1$ one obtains the Shannon's diversity or abundance given by $\lambda_1=1/\prod_{i=1}^R p_i^{p_i}$, or equivalently, $\lambda_1=\exp H_1$, where $H_1$ is the Shannon entropy; $\alpha=2$ provides the effective number of parties or concentration given by $\lambda_2=1/\sum_{i=1}^R p_i^2$; and $\alpha\to\infty$ leads to the dominance or contribution to the entropy of the dominant party given by $\lambda_\infty=1/\max p_i$. For a fixed time $t$, these entropies satisfy $\lambda_0\geq \lambda_1 \geq \lambda_2 \geq \lambda_\infty$, where the equality holds when the distribution is uniform.

\begin{table*}[ht!]
\centering
\small
\caption{Political entropies (Eq. \ref{eq:entropy}) and diversities (Eq. \ref{eq:diversity}).}
\label{tab:entropies}
\rowcolors{2}{white}{gray!12}
\begin{tabularx}
{1.0\textwidth}
{p{0.075\textwidth}
p{0.22\textwidth}
p{0.17\textwidth}
p{0.435\textwidth}}
\toprule
\textbf{Order} & 
\textbf{Entropy} ($H_\alpha$) & \textbf{Diversity} ($\lambda_\alpha$) & \textbf{Description}\\ 
\midrule
$\alpha=0$ & $H_0=\log R$ & $\lambda_0=R$ & Richness. Number of parties ($R$). \\
\hline
$\alpha=1$ & $H_1= -\sum_{i=1}^R p_i\log p_i$ & $\lambda_1=1/\prod_{i=1}^R p_i^{p_i}$ & Abundance. Overall political balance.\\
\hline
$\alpha=2$ & $H_2= -\log(\sum_{i=1}^R p_i^2)$ & $\lambda_2=1/\sum_{i=1}^R p_i^2$ & Concentration. Effective number of parties.\\
\hline
$\alpha\to\infty$ & $H_\infty=-\log(\max p_i)$ & $\lambda_\infty=1/\max p_i$ & Dominance. Weight of the majority party.\\
\bottomrule
\end{tabularx} 
\end{table*}


\section*{Case Study and Data}

\subsection*{Contemporary Mexico}

The history of modern Mexico unfolds across most of the 20th century during a highly dynamical period of societal change after the end of the Mexican Revolution around 1920. During this period, Mexico went through several decades of political consolidation, industrialization, social stabilization, and economic growth as it consolidated into a Federation comprised of 32 states (31 states and the capital, Mexico City), with federal and state-level executive, legislative and judicial branches. In this institutional framework, the President serves as the head of the Federal Executive, while state-level executive authority is held by Governors (or Head of Government in Mexico City). All executive offices operate under 6-year terms and reelection is constitutionally prohibited \cite{INE2017MexicanElectoralSystem}. Most significantly, during this period of stabilization, consolidation and development, Mexico underwent a major political regime change, moving from a hegemonic party government to an effective multi-party electoral system at the turn of the 21st century \cite{camp2012, IEEM2021CienAnios, torres2019democracy, AlfaroTapia2026}.

\begin{figure}[t!]
\includegraphics[width=1.0\textwidth]{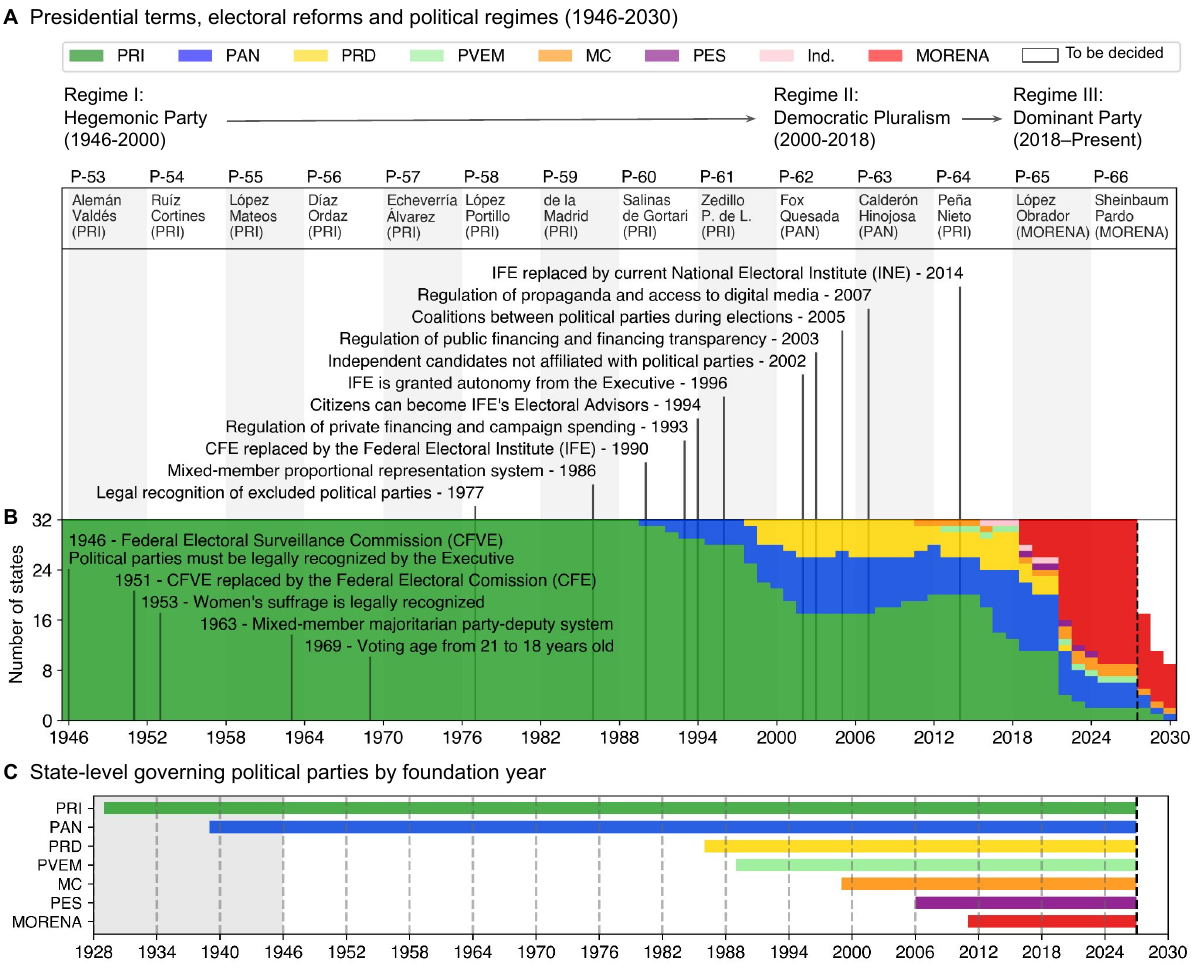}
\caption{\small \textbf{Mexican political evolution.} (A) Presidential terms, electoral reforms and political regimes. (B) Visualization of the number of states distribution per political party. Parties are differentiated according to the color key. Dotted-line indicates the 2027 midterm elections. (C) Governing political parties by foundation year. } 
\label{fig:fig1}
\end{figure}

The Institutional Revolutionary Party (PRI)---founded in 1929 originally as the National Revolutionary Party (PNR), then known as the Party of the Mexican Revolution (PRM) in 1938, to finally get its current name in 1946---was the hegemonic party during most of the 20th century \cite{Crespo2000FinHegemonia}. The PRI's regime started in 1946 during a period of great economic growth known as the ``Mexican Miracle'' with the first non-military president, Miguel Alemán. This period was characterized by PRI's absolute dominion over the federal and 32 local governments, and the General Congress, conformed by the the Senate and the Chamber of Deputies. Although other political groups existed, they represented a minority with no possibilities of winning local or federal elections. Nevertheless, as electoral reforms took place (see Fig. \ref{fig:fig1}A), Mexico experienced a regime change through the so-called ``transition to democracy'', a long process in which historically excluded political groups obtained legal recognition and representation (Reform of 1977), the congress consolidated into a mixed-member proportional representation system (Reform of 1986), and electoral authorities became autonomous from the executive branch in order to guarantee competitive elections at federal and local levels (Reforms of 1990 and 1996) \cite{horcacitas2003, meza2013alternancia, IEEM2021CienAnios, HernandezRamirez2023}. 

At the turn of the 21st century, Mexico experienced a historical political turnover during the presidential elections of 2000 when, for the first time, PRI lost to the National Action Party (PAN) candidate, former president, Vicente Fox \cite{Crespo2000EleccionAlternancia}. As the democratic multi-party system consolidated, political diversity increased in the executive and legislative branhces, and several political turnovers took place at federal and state levels (see Figs. \ref{fig:fig1}B-\ref{fig:fig1}C and Fig. S1 in Supplementary Materials). Parties that once were a minority started to win elections at local levels, such as: PAN, PRD (Democratic Revolution Party), PVEM (Ecological Green Party of Mexico), MC (Citizen's Movement), PES (Social Encounter Party), and even independent candidates \cite{santiago2015alternancia, gonzalez2017alternancia, garcia2010partidos, sevilla2021democratizacion, diaz2025thirty, murias2025alternancia}. 

The transition from one-party dominance to democratic pluralism was also accompanied by substantial changes in the organization of criminal activity and violence in Mexico. In particular, the progressive loss of PRI's subnational political control and the first gubernatorial turnovers during the 1990s contributed to the disruption of informal protection networks between government authorities and organized crime groups. These transformations, together with changes in intergovernmental coordination, have been identified as relevant factors in the onset of inter-cartel wars prior to the federal government's declaration of the so-called ``War on drugs'' in 2006, and in the subsequent escalation of criminal violence \cite{rios2015government, trejo2016federalism, trejo2018did, Trejo_Ley_2020}.

In recent times, the popular support of the PRI, along with other historically dominant parties such as PAN and PRD, has largely come to an end. A prolonged and widespread mistrust in government institutions---driven by poverty and economic inequality, political corruption, insecurity and organized crime violence---eroded the citizens' confidence in traditional governing parties \cite{rios2024mexico}. This context facilitated the rise of the National Regeneration Movement (MORENA), a highly supported political movement led by Andrés Manuel López Obrador, who became president from 2018 to 2024. MORENA's fast ascent as a dominant party (governing over 23 out of 32 states and representing more than 70\% of the population, currently around 133 million people), marked the beginning of a significant social, economic and political regime shift in Mexico, one that is being consolidated under sitting president Claudia Sheinbaum Pardo (2024-2030), the first woman to hold the office in the country’s history \cite{rios2024mexico, AnselmiDelTronco2026AMLO}.

In summary, the political history of contemporary Mexico could be broadly described in three dynamical regimes or stages according to the dominance of governing parties at federal and subnational levels \cite{sartori1976parties, garcia2010partidos} (see Fig. \ref{fig:fig1}): (I) the hegemonic party regime of PRI at national and subnational levels (1946-2000); (II) the multi-party system or democratic pluarlism regime (2000-2018), characterized by an effective electoral competition, coalitions, and emergence of new parties and independent candidates; (III) the dominant party regime characterized by the rise of MORENA (from 2018 to present). Importantly, these stages describe changes in the distribution of party control and should not by themselves be interpreted as a unidimensional classification of democratic quality.

\subsection*{Political distributions data}

In order to quantify the entropy associated with Mexico's political changes, we considered the distributions of number of states, $p^{(n)}(t)$, and population share per party, $p^{(s)}(t)$. For a fixed year, $t$, the distribution of number of states per party is created from the collection of frequencies given by $p_i^{(n)}(t)=n_i(t)/N$, where $n_i$ is the number of states under the government of the $i$-th party. Once $p^{(n)}(t)$ is defined, it is then possible to define the population share distribution, $p_i^{(s)}(t)=s_i(t)/S(t)$, where $s_i(t)$ is the corresponding state-level population under the government of the $i$-th party.

The information required to build the empirical distributions of number of states and population share per governing party is available from online sources. The data of governing parties was obtained from Wikipedia's lists of governors for each of the 32 Mexican states (see Supplementary Materials). From those lists, it was possible to define the start/end date of the governors' office and political party up to 2025. Also, based on the terms duration it was possible to define the governing parties for all states up to 2027 (midterm elections) while some states remain to be defined in elections towards 2030. The data of historical state-level population was obtained from CONAPO's official repository ``Projections of the Population of Mexico and the Federal Entities'' which contains subnational data from 1970 and projections to 2070 \cite{CONAPO2020}. 

The final datasets contain categorical information in tabular format on the number of states (nominal value) and population share, i.e., the fraction (percentage) of the country's population governed by a given political party per year (as of July 1st), from 1945 to 2030. The categories are: PRI, PAN, PRD, PVEM, MC, PES, I (Independent), MORENA, and Y (``To be defined'' in upcoming elections). Complementary, for comparison purposes, we also created the empirical distributions of number of senators and deputies using Wikipedia's lists of historical members of the Mexican congress (see Supplementary Materials). Based on this information, we created a dataset that contains the number of senators and deputies from 1937 (XXXVII Legislature) to 2027 (LXVI Legislature). All the datasets are available online (see Data Availability).

The case of the United States was also considered for comparative purposes (Appendix A). The data of governing parties was created using Wikipedia's lists of governors for each of the 50 states. In this case, we updated a pre-compiled version \cite{Conrady2021USGovernorDataset} and based on the terms duration it was possible to define the governing parties for all states up to 2026 (midterm elections) while some states remain to be defined in elections towards 2030. The data of historical state-level population was obtained from a pre-compiled version \cite{Tauberer2024} of the FRED's ``Annual Estimates of the Population for the U.S. and States, and for Puerto Rico'' \cite{FRED_population_estimates} and the Weldon Cooper Center population projections for all the 50 states \cite{CooperCenter2024}. The datasets contain categorical information in tabular format on the number of states (nominal value) and population share (percentage) per political party for each year, as of July 1st, from 1945 to 2030. The categories are: D (Democratic), R (Republican), Other (Independent), and Y (``To be defined'' in upcoming elections). These datasets are available online (see Data Availability).

\subsection*{Electoral democracy and violence data}

For the case of Mexico, we also considered annual data on electoral democracy and organized violence. The Electoral Democracy Index (EDI, variable \texttt{v2x\_polyarchy}) was obtained from the Varieties of Democracy (V-Dem) Dataset \cite{VDemv16}, for the period 1946–2025. The EDI is a composite index ranging from zero to one, that measures the quality of a democracy based on quantitative information related to five complementary dimensions of electoral democracy: elected officials, freedom and fairness of elections, freedom of expression and alternative sources of information, freedom of association, and suffrage. The EDI incorporates information on the institutional conditions under which political competition and participation take place.

Data on organized violence were obtained from the Uppsala Conflict Data Program (UCDP), covering the period 1989–2025 \cite{sundberg2012}. In particular, we considered deaths associated with non-state armed conflicts, defined as conflicts between organized armed groups in which neither of the opposing parties is a state government and which reach a minimum threshold of 25 battle-related deaths in a given year. In the Mexican context, this category captures primarily violence associated with conflicts between organized crime groups. To account for changes in the country's population throughout the analyzed period, the annual number of deaths associated with these conflicts was normalized by the total national population to obtain the lethality rate per 100 thousand inhabitants.

\section*{Results}

\subsection*{Political distributions, turnovers and regimes}

\begin{figure}[t!]
\includegraphics[width=1.0\textwidth]{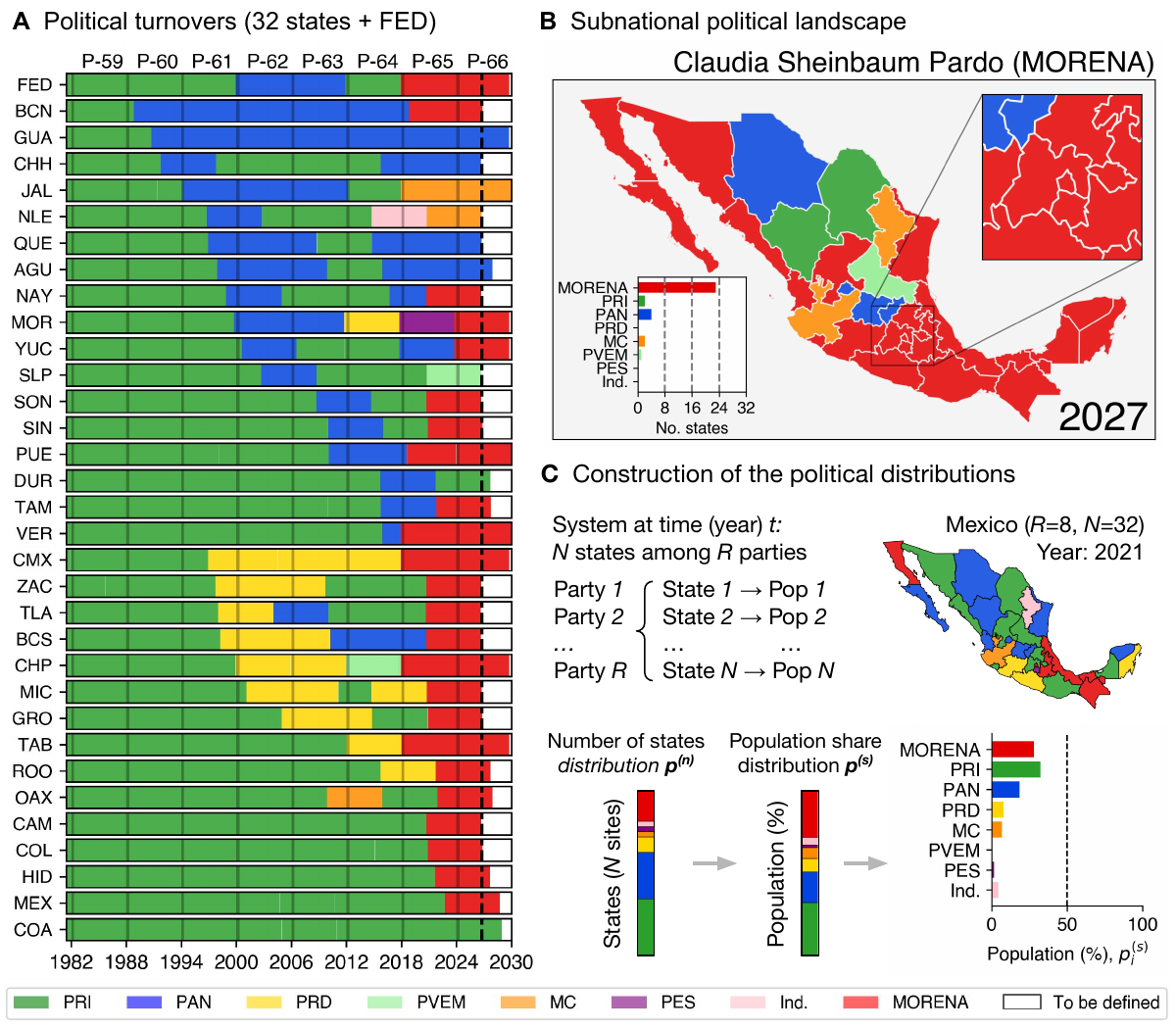}
\caption{\small \textbf{Political turnovers and distributions.} (A) Political turnovers for the 32 states, including the presidential/federal terms (FED). Parties are differentiated according to the color key. The vertical lines across the figure indicate the six-years presidential terms. The dotted line indicates the 2027 midterms. (B) Political landscape projected for 2027 (unchanged since 2024) based on official terms durations. The lower inset shows the number of states per party, the zoom showing Mexico City and its surroundings. (C) Schematic of the construction of the number of states and population share distributions.}
\label{fig:fig2}
\end{figure}

Contemporary Mexico is comprised of $N=32$ states that share a total population, $S(t)$, that has gone from 23 million people in 1946 to 133 million as of 2026 (see Fig. S2 in Supp. Materials). From its political history, it was found that a total of $R=8$ political parties have had a state-level government at some point in the period (see Figs. \ref{fig:fig1} and \ref{fig:fig2}). These governing parties are: PRI (Institutional Revolutionary Party), PAN ( National Action Party), PRD (Democratic Revolution Party), PVEM (Ecological Green Party of Mexico), MC (Citizen's Movement), PES (Social Encounter Party), MORENA (National
Regeneration Movement), and one independent governor. Here, governing parties were selected under a criteria of single winning parties or coalition-leading parties.

In the last 40 years, Mexico has shown a highly heterogeneous and dynamical subnational political landscape (see Fig. \ref{fig:fig2}A). This is mainly due to the political diversity of Mexico's electoral system, the asynchronous nature of federal and local elections, and the ever increasing number of political turnovers (meaning a change in the political party from one governorship to the next). These political turnovers happened gradually across the territory and presidential terms, mainly from PRI losing its role as an hegemonic party, and as Mexico transitioned into its different political regimes (see also Fig. S1 in the Supp. Materials). 

The PRI's debacle started in the 90's, in a context of social, economic and political crisis, as a democratic and pluralistic electoral system was establishing, the so-called ``transition to democracy''. Since 2000, PRI gradually lost political control, mainly to PAN and PRD, while in recent years (2018--Present) to MORENA, the current dominant party (see Fig. \ref{fig:fig2}B). Since 2024 and projecting to the 2027 midterms elections, MORENA governs over $23$ states, representing $71\%$ of the total population, leaving only $9$ states, $29\%$ of the population, to the rest of the parties. PRI governs only on $2$ of those states, accounting for just $4\%$ of the population (see also Figs. \ref{fig:figA1}D-\ref{fig:figA1}E in Appendix A). These changes in political control are captured in the yearly distributions of number of states, $p^{(n)}(t)$, and population share, $p^{(s)}(t)$, per party (see Fig. \ref{fig:fig2}C). By construction, the population share distribution implicitly encodes information from the number of states distribution. In fact, these two distributions are highly correlated as shown below.

 \begin{figure}[t!]
\includegraphics[width=1.0\textwidth]{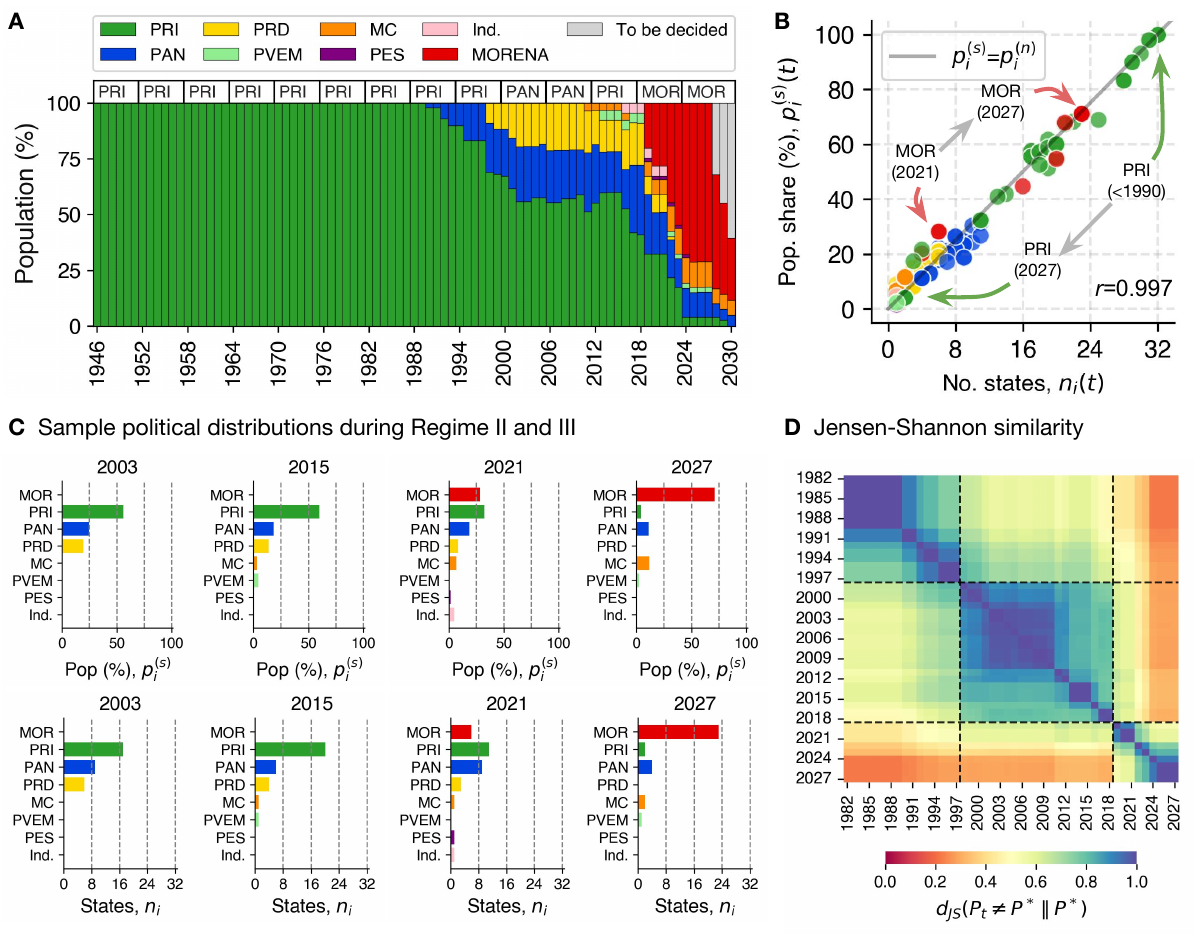}
\caption{\small \textbf{Evolution of political distributions across regime change.} (A) Population share per party from 1946 to 2030. Parties are differentiated according to the color key. Labels in the upper part indicate the presidential party in turn. (B) Population share $p_i^{(s)}(t)$ against the number of states per party $n_i(t)$ ($r$ is the Pearson correlation). (C) Sample distributions $p_i^{(s)}$ and $n_i$ during Regime II and III for the indicated years. (D) Jensen-Shannon similairty, $d_{JS}$. The dotted lines at 1998 and 2018 are used for illustrative purposes and separate the temporal blocks obtained from a Louvain community detection algorithm (see also Fig. S4 in Supp. Materials).}
\label{fig:fig3}
\end{figure}

A visualization of the distribution of population share per party from 1946 to 2030 is presented in Fig. \ref{fig:fig3}A. For each year, the distributions are well defined up to the midterms of 2027. In Fig. \ref{fig:fig3}B, a comparison of population share against number of states per party, $p_i^{(s)}(t)$ \textit{vs} $n_i(t)$, respectively, is presented. As previously stated, these two quantities are highly correlated, with a Pearson coefficient $r=0.997$, indicating that, in the Mexican case, the territorial control and population representation variables are proportional and good proxies. This is exemplified in Figs \ref{fig:fig3}C, where sample distributions are compared for Regime II, that corresponds to the multi-party pluralistic period from 2000 to 2018 where minority parties started to gain subnational control over a still dominant PRI, governing over $50\%$ of the states and $50\%$ of the population; and Regime III, that corresponds to MORENA's rapid ascent as new dominant party since 2018. 

The variations of political control during regime change are quantified using the Jensen-Shannon similarity, $d_{JS}$, between the distributions of population share $p_i^{(s)}(t)$ at two different times. In this case, $d_{JS}=1-(D_{JS})^{1/2}$, where $D_{JS} = H(M)-H(P)/2-H(Q)/2$, with $M=(P+Q)/2$. Here, $D_{JS}$ is the Jensen-Shannon divergence expressed here in terms of the Shannon entropy, $H$, \cite{hamza2003jensen, van2014renyi}. The distributions $P=P_t$ and $Q=P^*\neq P_t$ take values from $p_i^{(s)}(t)$ for different $t$. As shown in Fig. \ref{fig:fig3}D, the Jensen-Shannon similarity reveals temporal blocks closely associated with Regimes I, II and III. In fact, these blocks reveal that Regimes I and II have fuzzy temporal boundaries, indicating the prevalence of political actors with similar political weight as the fist transition to democracy took place. However, the years associated with Regime III (2018-2027) exhibit strong similarity among them and less so with the years prior, showing that Mexico has recently experienced a high surprise in its political history due to the emergence of a new and dominant political actor, the MORENA party (see also Fig. S4 in Supp. Materials).

\subsection*{Political entropy and diversity}

The entropy dynamics associated with Mexico's subnational political turnovers is more nuanced than that of a simple two-party system, e.g., the stationary state that seems to characterize the United States (see Appendix A). In the Mexican case, the $N=32$ states and their associated population, $S(t)$, are dynamically partitioned among a varying number of governing parties ($R=8$ in total) as the country goes through its different political regimes. As the system becomes more pluralistic, and new parties gain or lose territorial control, both the support and relative weights of the distributions change across time as shown above. These two complementary features are captured by the R\'enyi-based political entropy, $H_\alpha(t)$, and diversity, $\lambda_\alpha(t)$, for different values of $\alpha$: richness or real number of parties for $\alpha=0$, abundance for $\alpha=1$, concentration or effective number of parties for $\alpha=2$, and dominance for $\alpha\to\infty$ (see Table \ref{tab:entropies}). 

\begin{figure}[t!]
\includegraphics[width=1.0\textwidth]{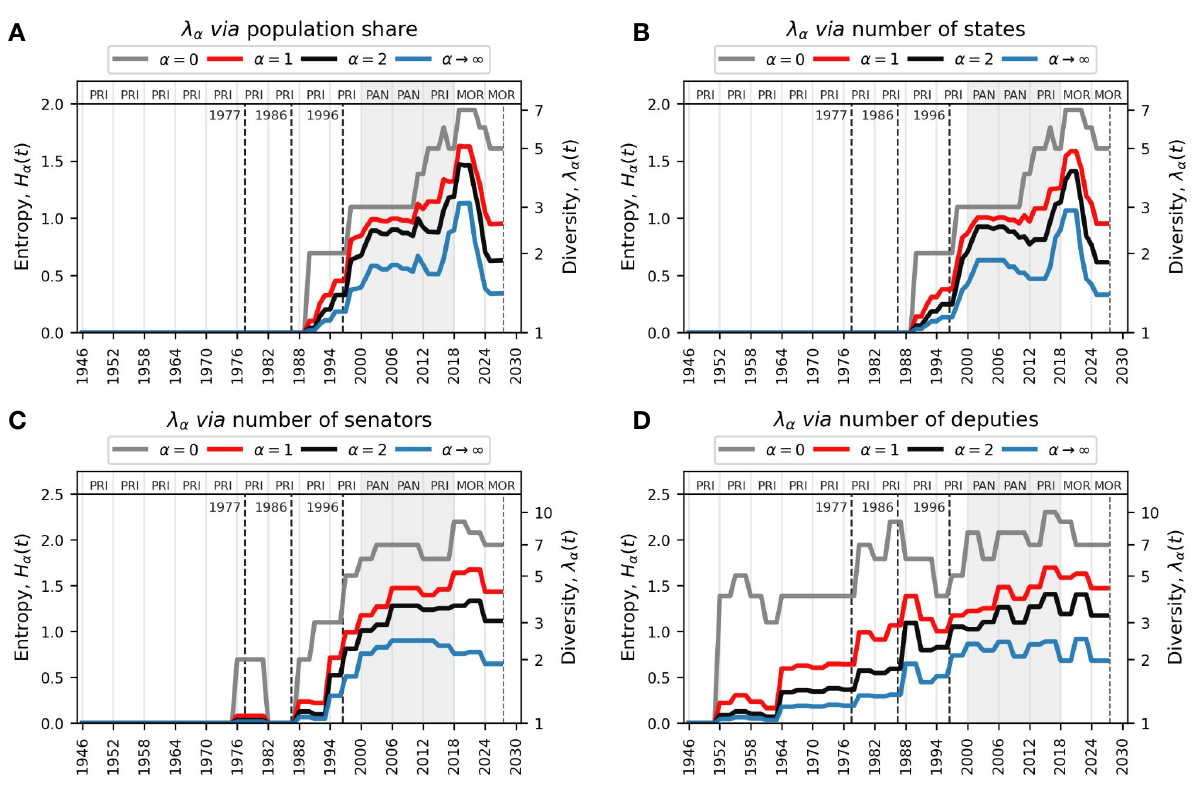}
\caption{\small \textbf{Political entropy and diversity.} Entropy $H_\alpha(t)$ and diversity $\lambda_\alpha(t)$ quantified for different values of $\alpha$ and for the distributions of: (A) the population share, $p_i^{(s)}(t)$,  (B) the number of states, $p_i^{(n)}(t)$. In addition, results obtained from the Mexican general Congress distributions: (C) the number of senators, (D) number of deputies. The dotted lines indicate three important electoral reforms (1977, 1986, and 1996) that led to the pluralistic regime (2000-2018) indicated by the shadowed region.}
\label{fig:fig4}
\end{figure}

The entropy and diversity (on the right y-axis) obtained from the distributions of population share, $p_i^{(s)}(t)$, and number of states, $p_i^{(n)}(t)$, are shown in Figs. \ref{fig:fig4}A-\ref{fig:fig4}B. Both sources display almost identical non-stationary dynamical behavior, as expected from their strong correlation discussed above. During most of Regime I, political power remained concentrated in PRI and the system stayed at its minimum possible entropy, $H_\alpha(t)=0$, and diversity, $\lambda_\alpha(t)=1$, independently of $\alpha$. As electoral reforms took place (1977, 1986, and 1996 among the most important), the first subnational political turnovers at the end of the 1980s broke this configuration and initiated a sustained increase in entropy. Throughout the 1990s, the expansion of PAN and PRD governments progressively redistributed political control, producing the transition from the minimum diversity state toward the pluralistic configuration that characterized the next regime.

During Regime II (2000-2018), the entropy remained comparatively high and fluctuated around a first plateau value (see Fig. \ref{fig:fig4}). This state was mainly characterized by the coexistence of PRI, PAN and PRD as the principal governing parties, together with the gradual appearance of additional minority parties. However, the highest values of entropy/diversity were not attained during this relatively persistent pluralistic plateau, but during the subsequent reorganization of the system around 2018-2021, as MORENA rapidly gained state governments marking the beginning of Regime III (2018-Present). Within a short period of time, several political groups temporarily shared substantial fractions of territorial and population control. Consequently, the system reached a local maximum of political diversity. Notably, this maximum is associated with the replacement of the previous party structure rather than to a stationary state of maximum pluralism. 

\begin{figure}[t!]
\includegraphics[width=1.0\textwidth]{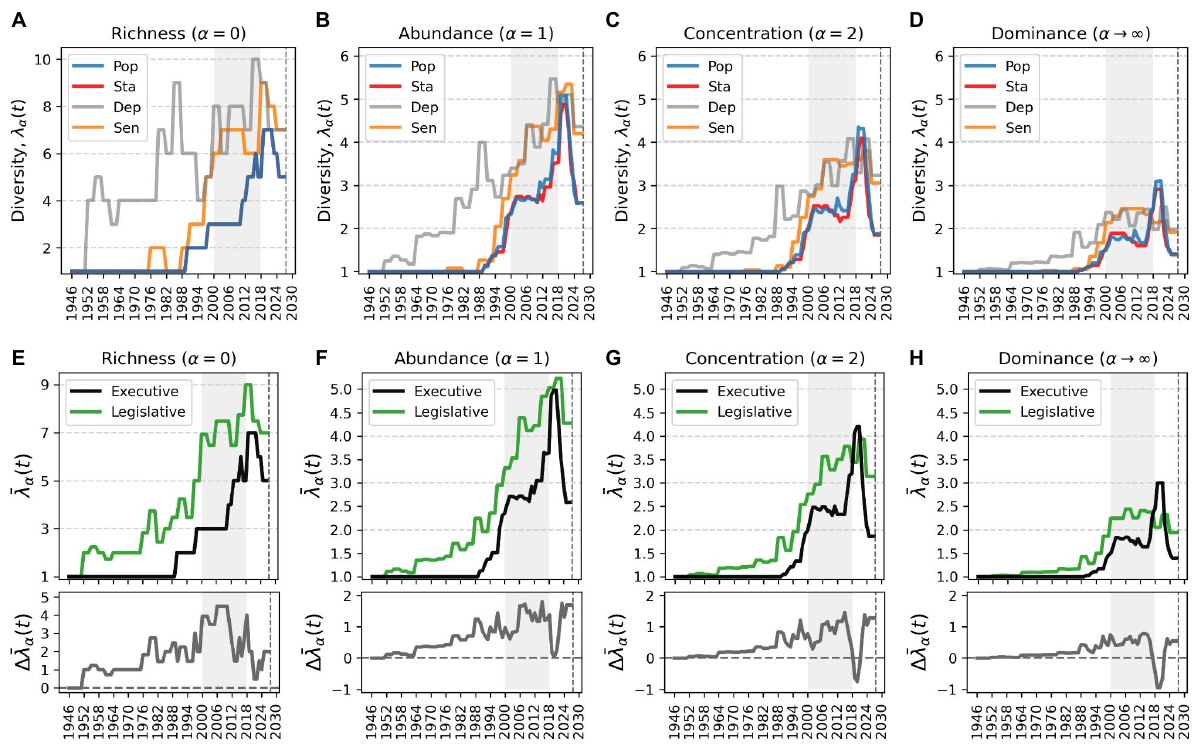}
\caption{\small \textbf{Political diversities.} Political diversity, $\lambda_\alpha(t)$, as quantified from the population share distribution (Pop), the number of states distribution (Sta), the number of senators (Sen), and the number of deputies (Dep) per party, and according to the value of $\alpha$: (A) richness or number of parties ($\alpha=0$); (B) abundance ($\alpha=1$); (C) concentration or effective number of parties ($\alpha=2$); and (D) dominance ($\alpha\to\infty$). In (E)-(H), the Executive curve corresponds to the geometric mean, $\bar\lambda_\alpha(t)$, of the diversities of the population share (Pop) and number of states (Sta), whereas the Legislative curve corresponds to the geometric mean of the diversities of the number of senators (Sen) and number of deputies (Dep). Below, $\Delta\bar\lambda_\alpha(t)$ is the difference between the Legislative and Executive curves. In all plots, the shadowed region highlights the Regime II (2000-2018).}
\label{fig:fig5}
\end{figure}

After this maximum, all entropy/diversity measures with $\alpha>0$ exhibit a pronounced reversal associated with the consolidation of MORENA as the new dominant party. By 2027, several parties remain represented at the state level, and therefore the richness (diversity of order $\alpha=0$) remains considerably larger than one. Nevertheless, their contributions are highly unequal. For $\alpha=2$, the diversity based on population share and number of states decreases to approximately $\lambda_2\simeq2$, meaning that the observed multi-party distribution has a concentration equivalent to only about two equally represented parties (see Fig. \ref{fig:fig4}A and \ref{fig:fig4}B). Similarly, the dominance diversity, $\lambda_\infty$, decreases even further to approximately $1.5$, consistent with MORENA governing close to $70\%$ of both the states and the population. Thus, the present configuration simultaneously exhibits relatively high party richness and low effective diversity, illustrating how the different orders of the Rényi family distinguish between the existence of parties and their actual contribution to political power.

This distinction between the different $\alpha$ orders of the Rényi diversity are directly compared in Figs. \ref{fig:fig5}A-\ref{fig:fig5}D. The richness, $\lambda_0$, is the observable most sensitive to the appearance of minority parties, since every party with a nonzero contribution is counted equally. In contrast, the abundance, $\lambda_1$, incorporates the complete distribution of political weights, while the concentration, $\lambda_2$, increasingly emphasizes the larger parties. Finally, $\lambda_\infty$ depends only on the weight of the dominant party. Consequently, the differences between the four empirical political distributions become progressively smaller as $\alpha$ increases. This shows that a substantial part of the institutional differences observed in richness originates from small political groups whose contributions become increasingly suppressed when greater weight is assigned to the largest parties.

For comparison purposes, an analysis of the Federal Legislative branch is also included as a counterpart of the socio-spatial entropy dynamics captured by the subnational Executive. In fact, the political distributions based on the number of senators and deputies in the Mexican Congress also represent a complementary chronology of political diversification \cite{laakso1979effective, taagepera2007predicting}. However, the number of senators and deputies is highly controlled by electoral reforms, specifically, since the reform of 1986, that forced the mixed-member proportional representation party system. The effect of such \textit{de jure} intervention is not present at the state-level Executive level, that reflects a more direct or \textit{de facto} popular representation. 

The corresponding entropy and diversity calculated from the distributions of senators and deputies per party are presented in Figs. \ref{fig:fig4}C-\ref{fig:fig4}D, and also in Figs. \ref{fig:fig5}A-\ref{fig:fig5}D. In particular, the Chamber of Deputies exhibits nonzero entropy considerably earlier than the state-level Executive, reflecting the presence of minority parties in Congress even during the hegemonic regime. This is especially evident for $\alpha=0$, where several parties were formally represented in the Chamber of Deputies while the executive distributions remained at $\lambda_0=1$. However, the corresponding values of $\lambda_1$, $\lambda_2$, and particularly $\lambda_\infty$, remained comparatively low, indicating the differences in legislative power of the represented parties.

Furthermore, a marked increase in legislative entropy is subsequently observed around the major electoral reforms, although with differences between the two chambers (see Figs. \ref{fig:fig4}C-\ref{fig:fig4}D). The diversification of the Chamber of Deputies precedes that of the Senate, while the latter undergoes a more abrupt increase during the 1990s, similar to the subnational Executive. By the beginning of Regime II, both chambers exhibit substantially higher effective diversity, in parallel with the expansion of political competition at the subnational level. Nevertheless, throughout most of the period the Legislative branch remains more diverse than the Executive, particularly when minority party representation is taken into account. In addition, it does not display the abrupt changes observed in Regime III as diversity increased and MORENA became dominant.

These differences are summarized in Figs. \ref{fig:fig5}E-\ref{fig:fig5}H, in terms of the mean Executive and mean Legislative diversities at a given time, $\bar{\lambda}_\alpha(t)$. For the Executive, this quantity is defined as the geometric mean between the population diversity and the number of states diversity, while the Legislative diversity is obtained analogously from the geometric mean between Senate and Chamber of Deputies diversities. The difference between both quantities (Legislative minus Executive), $\Delta\bar{\lambda}_\alpha(t)$, is positive during most of the analyzed period, showing that political diversification generally appeared earlier and remained stronger in the Legislative branch than in state-level executive control. The largest differences occur for richness ($\alpha=0$), whereas they progressively decrease for the other values of $\alpha$. Therefore, much of the Legislative-Executive discrepancy is associated with minority-party representation rather than with the distribution among the largest political forces. Notably, a brief inversion of this relation is observed around the recent reorganization of the party system (2018-2021), particularly for $\alpha=2$ and $\alpha\rightarrow\infty$. During the rapid expansion of MORENA, the state-level Executive temporarily became more diverse than the Legislative branch as territorial control was redistributed among the incoming and incumbent parties. This effect disappears as MORENA consolidates its dominance. 

Taken together, the results in Figs. \ref{fig:fig4} and \ref{fig:fig5} reveal a sequence from minimum entropy under PRI hegemony (Regime I), through a prolonged increase toward democratic pluralism (Regime II), followed by a maximum associated with the reorganization of the party system, and finally a return toward lower effective diversity under a new dominant-party configuration (Regime III). Importantly, this trajectory is not a simple reversal to the initial state, the contemporary regime retains substantially greater political richness and institutional heterogeneity than the original PRI hegemony, despite the renewed concentration of executive political power.

\subsection*{Political entropy \textit{vs} democracy and violence variables}

The previous results show that the political entropy associated with the subnational Executive and the Federal Legislative branches capture complementary dimensions of the political transformation of Mexico. In order to further explore the information conveyed by these measures and their relation with other social factors, we compare their temporal evolution with two relevant sociopolitical variables: the V-Dems' Electoral Democracy Index (EDI, \texttt{v2x\_polyarchy}), a composite index ranging from zero to one that measures the quality of a democracy, and the lethality rate associated with non-state armed conflicts (number of deaths per 100 thousand inhabitants) from the Uppsala Conflict Data Program (UCDP) \cite{sundberg2012, davies2026} (for further details see ``Electoral democracy and violence data''). For this purpose, we consider the mean political entropy, $\bar{H}_\alpha(t)$, defined as the logarithm of the geometric mean diversity $\bar{\lambda}_\alpha(t)$ previously defined for the Executive and Legislative branches (Figs. \ref{fig:fig5}E-\ref{fig:fig5}H).

\begin{figure}[t!]
\includegraphics[width=1.0\textwidth]{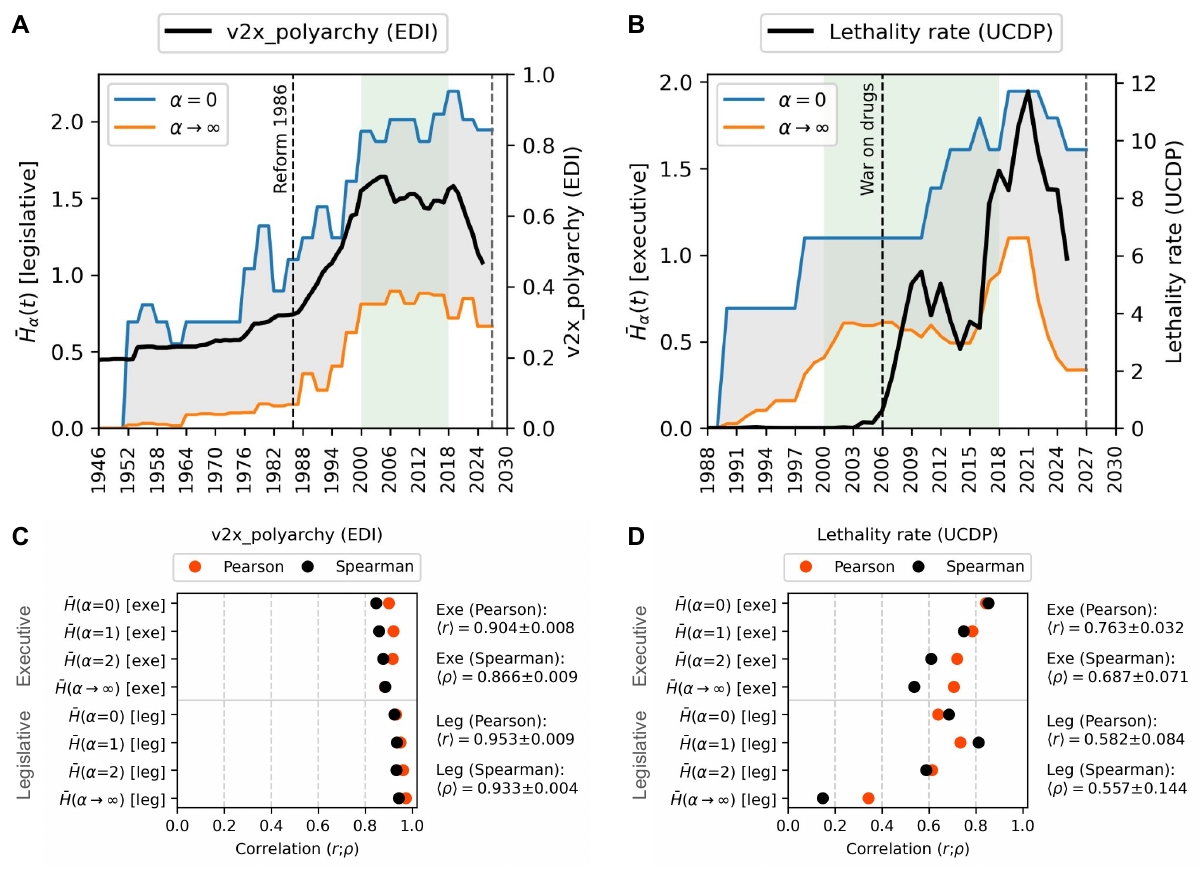}
\caption{\small \textbf{Political entropy \textit{vs} democracy and violence variables.} (A) Comparison of the legislative political entropy, $\bar H_\alpha(t)$, from $\alpha=0$ to $\alpha\to\infty$, with V-Dem's EDI (\texttt{v2x\_polyarchy}). (B) Comparison of the executive political entropy, $\bar H_\alpha(t)$, from $\alpha=0$ to $\alpha\to\infty$, with UCDP-based lethality rate (number of deaths in non-state conflicts per 100 thousand inhabitants). In (A)-(B), the shadowed region highlights the Regime II (2000-2018). Pearson, $r$, and Spearman, $\rho$, correlation coefficients of the (C) EDI and (D) lethality rate with the executive and legislative political entropies for $\alpha=\{0,1,2,\infty\}$. Correlations were computed over the common observation period of each pair of time series, without including the projected political distributions beyond the availability of the EDI and UCDP data. The averages $\langle r\rangle$ and $\langle \rho\rangle$ correspond to the mean (and standard errors) of the corresponding coefficients across Rényi orders.}
\label{fig:fig6}
\end{figure}

In Fig. \ref{fig:fig6}A, a comparison between the Federal Legislative political entropy (1946-2027) and the EDI (1946-2025) is presented. Both quantities exhibit remarkably similar dynamical behavior throughout the analyzed period. The gradual increase in electoral democracy (as quantified by the EDI) during Regime I, particularly since the electoral reform of 1986 (mixed-member proportional representation system), coincides with the increase in legislative entropy as minority parties gained representation and political weight in Congress. Subsequently, both quantities attain comparatively high values during Regime II and exhibit a reduction in recent years as the new dominant-party configuration consolidates. 

The similarities between these time series are quantified using the Pearson ($r$) and Spearman ($\rho$) correlation coefficients for the different orders of the Rényi entropy (see Fig. \ref{fig:fig6}C). The values of both coefficients are positive and close to unity and, in particular, Legislative entropy exhibits slightly higher correlations than the Executive counterpart. In particular, averaging over the four Rényi orders, the Legislative entropy yields correlation coefficients of $\langle r \rangle = 0.953 \pm 0.009$ and $\langle \rho \rangle = 0.933 \pm 0.004$, indicating a consistent association with electoral democracy across the different dimensions of political entropy. Furthermore, the small variations of the coefficients across the values of $\alpha$ indicate that the association with electoral democracy is consistently captured by the different contributions to political entropy, from party richness ($\alpha=0$) to the relative weight of the dominant party ($\alpha\to\infty$). These results are consistent with the institutional nature of legislative diversification, which, as discussed above, is closely related to the electoral reforms that facilitated Mexico's transition to democracy.

On the other hand, an interesting and contrasting result is obtained when comparing the subnational Executive political entropy with the lethality rate associated with non-state armed conflicts, i.e., those involving organized crime groups in Mexico (see Fig. \ref{fig:fig6}B). According to the Uppsala Conflict Data Program (UCDP), a non-state conflict is defined as ``the use of armed force between two organized armed groups, neither of which is the government of a state, which results in at least 25 battle-related deaths in a year'' \cite{sundberg2012, davies2026}. In this case, the increase in violence since the beginning of the so-called ``War on drugs" (2006), in particular the pronounced increase around the transition between Regimes II and III, displays similarities with the evolution of the political entropy. 

The maximum lethality rate occurs around the maximum of Executive entropy, when territorial and population control was being rapidly redistributed among political parties (Fig. \ref{fig:fig4}), and the maximum difference between Executive and Legislative diversity (Fig. \ref{fig:fig5}). Subsequently, both quantities decrease as the system evolves towards a new configuration of political dominance. As shown in Fig. \ref{fig:fig6}D, the correlations with the lethality rate tend to be higher for the Executive entropy than for the Legislative entropy. The corresponding mean correlation coefficients for the Executive entropy are $\langle r \rangle = 0.763 \pm 0.032$ and $\langle \rho \rangle = 0.687 \pm 0.071$. In contrast to the results obtained for the EDI, the correlations with the lethality rate exhibit a greater dependence on the order $\alpha$, being generally higher for the entropy measures that account for the multiplicity of political actors than for those determined predominantly by the weight of the largest party. This suggests that, in the Mexican case, the dynamics of non-state armed conflicts are more closely associated with the subnational heterogeneity of Executive political control.

Overall, the results in Fig. \ref{fig:fig6} provide preliminary evidence that the political entropy framework is capable of capturing different aspects of sociopolitical dynamics depending on the institutional and territorial dimension from which the political distributions are constructed. Although these correlations do not establish causal relationships, they motivate further investigation of the dynamical interdependence between the distribution of political power, democratic institutions, and violence as interacting components of a complex sociopolitical system.

\section*{Discussion}

In this article, we have studied the political regime transformation of contemporary Mexico (1946-2027) considering the country as a spatial sociopolitical system, that is, a nation divided in territories with a corresponding population and an evolving number of political parties (Figs. \ref{fig:fig1} and \ref{fig:fig2}). Using entropy/diversity measures based on the Rényi family, we showed that indeed such political regime transformation can be represented quantitatively as a sequence of changes in the annual distributions of political power based on the number of states and population share governed by each political party, together with complementary distributions of seats in the Senate and Chamber of Deputies (Figs. \ref{fig:fig3} and \ref{fig:fig4}). 

\subsubsection*{Political entropy and regime change}

The results reveal a strongly non-stationary evolution of the distribution of political power (Fig. \ref{fig:fig4}). At the subnational executive level, the system begins in a configuration of essentially minimum entropy/diversity, corresponding to the territorial hegemony of PRI (1946-2000). Then, the first gubernatorial turnovers and the progressive expansion of alternative parties produce a sustained redistribution of political control. During the multi-party regime (2000–2018), the entropy remains comparatively high and fluctuates around a plateau dominated principally by the coexistence of PRI, PAN, and PRD. This is followed by a short-lived diversity maximum after which the effective diversity declines as MORENA becomes a dominant party and the principal holder of state governments (2018-2027). The resulting sequence is therefore non-monotonic: hegemony is followed by diversification, then a sharp peak, and finally a renewed concentration. The sharp peak is particularly informative: the largest entropy observed occurs while the previous distribution of political power is being replaced by another. During this interval, declining incumbent parties, minority parties and an expanding new party possess substantial political weight. In this scenario, high political entropy characterizes a transitional configuration rather than a stable regime, and thus distinguishes diversity from stability.

The Rényi spectrum provides additional information that would be lost if political diversity were represented by a single quantity (Figs. \ref{fig:fig5}A-\ref{fig:fig5}D). The richness, $\lambda_0$, records every party holding at least one territorial unit and therefore remains sensitive to small political groups. Shannon diversity or abundance, $\lambda_1$, incorporates the full distribution of political weights and provides a first measure of overall balance, while $\lambda_2$ concentration, equivalent to the Laakso-Taagepera effective number of parties in this context, gives progressively greater relevance to the largest political forces. Finally, $\lambda_\infty$ depends exclusively on the contribution of the dominant party. This distinction is especially relevant for the current regime configuration in which the number of represented parties remains considerably larger than during the original PRI hegemonic period, but most of those parties contribute only small fractions of territorial and population control. Consequently, party richness remains comparatively high while abundance, concentration and dominance diversity decrease substantially. 

This finding also illustrates why political entropy should not be interpreted as a direct measure of democratic quality. Neither high entropy nor maximum party diversity is intrinsically equivalent to a well-functioning democracy, just as low entropy does not uniquely identify an authoritarian system. The quantities introduced here instead measure the distribution and concentration of party control. A same effective diversity could, in principle, arise from political systems with very different electoral rules, civil liberties, institutional guarantees, and levels of political participation. This distinction parallels recent analyses of V-Dem data showing that important political characteristics can be hidden by one-dimensional aggregate indices and that different dimensions of electoral systems may evolve differently \cite{wiesner2024,pirker2025}. In this context, the strong correlations between Federal Legislative entropy and the Electoral Democracy Index (Figs. \ref{fig:fig6}A and \ref{fig:fig6}C) suggest that the redistribution of legislative power among political parties captures a relevant structural component of Mexico's democratization process. Nevertheless, the distribution of political power and the democratic conditions under which such a distribution emerges remain conceptually distinct. Political entropy should, therefore, be understood as a complementary macroscopic observable of political organization rather than as a replacement for multidimensional measures of democracy.

The Jensen-Shannon analysis (Fig. \ref{fig:fig3}D) reinforces this distributional interpretation of political regimes. Instead of assigning a regime to each year a priori, similarity between yearly population-share distributions reveals internally coherent temporal blocks that closely correspond to the historical sequence identified from Mexico's political development. The boundaries between the first two configurations are comparatively diffuse, consistent with the gradual nature of Mexico's transition, during which incumbent and emerging political forces coexisted for many years. In contrast, the years associated with the recent restructuring form a comparatively distinctive group because the rapid rise of MORENA substantially changed the relative weights of the political distributions. Thus, regime boundaries appear not as instantaneous switches but as regions of variable similarity between macrostates.

\subsubsection*{Institutional political entropy dynamics}

The comparison between Executive and Legislative institutions further shows that political diversification depends on the administrative and institutional levels (Figs. \ref{fig:fig5}E-\ref{fig:fig5}H). Minority parties appeared in the Chamber of Deputies long before they controlled state governments, and legislative diversity remained above executive diversity throughout most of the analyzed period. The largest discrepancy occurs for the richness ($\alpha=0$), demonstrating that much of this difference comes from the formal representation of relatively small parties. This is consistent with the institutional development of the Mexican electoral system: reforms expanded minority representation in the legislature before the territorial distribution of gubernatorial power became strongly pluralized. The state-level Executive and the federal Legislature therefore provide different projections of the same broader political transformation rather than redundant measurements of it. This multilevel behavior highlights the usefulness of seeing political institutions as a complex dynamical system, where regime persistence must be distinguished from robustness to perturbations, and where democratic stability depends on feedback mechanisms, institutions, norms, and expectations, rather than on a single state variable \cite{wiesner2018stability, eliassi2020science}. From this perspective, the entropy trajectories measured here describe one component of political organization (i.e., the distributions of party control) but do not establish by themselves whether a regime (democratic or not) is stable. 

Recent complexity-based analyses of political regimes suggest several natural extensions of this approach. For example, it has been demonstrated that high-dimensional V-Dem data contain politically meaningful dimensions beyond an aggregate democracy index \cite{wiesner2024} and subsequently, that political trajectories can display distinct diffusive regimes: consolidated democracies and some stable autocracies exhibit subdiffusive behavior, intermediate regimes can resemble standard random walks, and destabilizing configurations can become superdiffusive \cite{pirker2025}. These analyses describe movement through a multidimensional space of institutional characteristics, whereas the present entropy framework provides a specific observable describing how political control is distributed among competing parties within a country. Furthermore, the broader study of governance and law as complex systems provides a similar motivation for analyzing several institutional layers simultaneously \cite{siegenfeld2022developments, wiesner2018stability, eliassi2020science, vivo2025complex}. For example, legal systems can be represented as networks connecting legislation, judicial decisions, and institutional actors, while networked models of governance emphasize the organization of information and decision-making across overlapping groups \cite{vivo2025complex, hebert2025governance}. The Executive-Legislative differences observed here suggest that an analogous multilevel representation may be useful for political regime analysis: subnational governments, legislative chambers, parties, voters, electoral institutions, and geographic territories can be treated as interacting layers whose collective organization evolves at different rates.

\subsubsection*{Political entropy and violence}

A particularly relevant finding in this context is the relationship between political regime dynamics and the occurrence of armed conflicts. Previous studies have suggested that intermediate political regimes and periods of political transformation are particularly susceptible to internal conflict, although the generality of this relationship remains debated \cite{hegre2001toward, jones2018there}. More recently, it was showed that the occurrence of internal armed conflicts is associated with particular regions of the political diffusion manifold and their corresponding dynamical regimes \cite{pirker2025}. These results emphasize the relevance of distinguishing the characteristics of a political regime from the dynamics through which such a regime evolves. 

Our results for Mexico (Figs. \ref{fig:fig6}B and \ref{fig:fig6}D) provide a complementary perspective: the association between subnational Executive entropy and the lethality of non-state armed conflicts suggests that the redistribution of political power across territorial units may constitute another relevant macroscopic observable for the study of political instability and violence. In particular, these findings can be discussed in the context of the political foundations of criminal wars proposed by Trejo and Ley \cite{trejo2018did, Trejo_Ley_2020}. According to these authors, during the period of one-party dominance, informal protection networks developed between political authorities, law enforcement institutions, and criminal organizations, contributing to a relatively persistent organization of illicit markets. As Mexico underwent its transition to democracy, the increasing number of subnational political turnovers disrupted these arrangements, introducing uncertainty into the relationships between political and criminal actors and creating conditions for violent competition among criminal organizations. Furthermore, the fragmentation of political power across different levels of government affected intergovernmental coordination and the implementation of security policies, contributing to the escalation of violence \cite{rios2015government, trejo2016federalism}.

In this context, the political entropy introduced here provides a macroscopic observable of the fragmentation of political control, which may indirectly reflect changes in the institutional environment under which criminal organizations operate. The stronger correlations observed between non-state conflict lethality and subnational Executive entropy are consistent with the territorial and institutional nature of the mechanisms identified by Trejo and Ley. Particularly noteworthy is the temporal correspondence between the maximum of subnational Executive entropy and the maximum lethality rate during the recent reorganization of Mexico's party system (Fig. \ref{fig:fig6}B). This observation motivates the hypothesis that periods of substantial redistribution of political control may be accompanied by the destabilization and reconfiguration of existing formal and informal institutional arrangements, potentially favoring the emergence or intensification of violent conflicts. 

Importantly, this interpretation does not imply that political diversity or democratization necessarily generates violence, nor that the concentration of political power is sufficient to prevent it. Rather, it suggests that the dynamics of political control and the reorganization of its associated institutional networks may be relevant to understanding the dynamics of organized violence. Furthermore, political entropy does not explicitly encode the identity of the governing parties, the spatial configuration of territorial control, or the informal networks connecting political and criminal actors, all of which may be relevant to the dynamics of violence.

\subsubsection*{Limitations and future work}

Several limitations should therefore be considered. First, the present entropy measures describe realized governmental control rather than individual voter preferences. In our results, a state contributes to the political distribution according to its governing party even when the corresponding election was closely contested. Second, coalition governments are represented according to a single winning or coalition-leading party, which necessarily reduces information about inter-party cooperation. Third, the population-share distribution assigns the population of an entire state to its governing party and should consequently be interpreted as population under a particular state government rather than as the fraction of citizens supporting that party. Fourth, state and population distributions are strongly correlated in the Mexican case, but this relationship need not hold in countries where territorial units differ more strongly in population or where political support is geographically concentrated. Finally, entropy evolution in time identify structural reorganization but cannot establish the causal mechanisms producing it. Electoral reforms, economic conditions, political mobilization, institutional trust, violence, and other processes may all contribute to the observed changes and require separate causal analysis.

These limitations point toward several extensions. First, the current results on state-level political distributions would benefit from an analysis at smaller scales such as municipalities or electoral sections. Even more, an entropy analysis based on electoral data should be useful to understand measures based on realized government control from those based on voter preferences as well as to identify more exact population share representation. A further relevant extension is a comparative analysis across countries and political systems, which would make it possible to determine whether general entropy dynamical patterns occur across nations and historical regime transitions. The exploratory correlation analysis presented here motivates a more comprehensive analysis of political entropy in relation to the different institutional dimensions of democracy, as well as complementary observables of violence. In particular, the temporal relationship between political turnovers, the redistribution of territorial control, and the reorganization of institutional and criminal networks constitutes a relevant direction for understanding the political foundations of organized violence in Mexico. Nevertheless, given the non-stationary nature of the time series analyzed here, formal analyses of temporal dependence, lagged relationships, and potential causal mechanisms remain necessary. Such analyses are beyond the scope of the present article.

\section*{Conclusion}

The complexity of social and political systems cannot be captured by a single index and, therefore, they must be studied considering their many dynamical and interdependent dimensions \cite{vivo2025complex, jusup2022social, wiesner2018stability, eliassi2020science}. Our results align with this perspective. In particular, the entropy and diversity measures proposed here show that the political transformations of contemporary Mexico can indeed be represented quantitatively as a sequence of changes in the distribution of political power. The Rényi family makes explicit distinctions in those distributions by separating the number of represented political groups from their effective weight contribution. Together with different sources of institutional information, the results also provide complementary chronologies of political diversification and control at different scales (e.g., federal \textit{vs} subnational) and political dimensions (e.g., legislative \textit{vs} executive), demonstrating that political change is intrinsically multidimensional and multiscale. Furthermore, the contrasting associations of Federal Legislative and subnational Executive entropy with electoral democracy and organized violence provide preliminary evidence of the potential of this framework to connect the distribution of political power with the evolution of other sociopolitical variables. Political entropy, therefore, provides a compact information-theoretic description that complements existing complexity approaches to social and political systems.


\appendix
\section*{Appendix A: Entropy of two-party systems}
\setcounter{figure}{0}
\renewcommand{\thefigure}{A\arabic{figure}}

Let us consider two simple cases of systems with two governing political parties at the subnational level: first, the case of the United States (US) from 1945 to 2029, as a paradigmatic example of a country with a two-party system under a stable democratic regime (for details on the US data see Case Study and Data); second, the case of Mexico's PRI, that is, a hypothetical two-party system with hegemonic PRI on one side and the rest of the political parties on the other, as an example in which a hegemonic party becomes a minority. 

\begin{figure}[t!]
\includegraphics[width=1.0\textwidth]{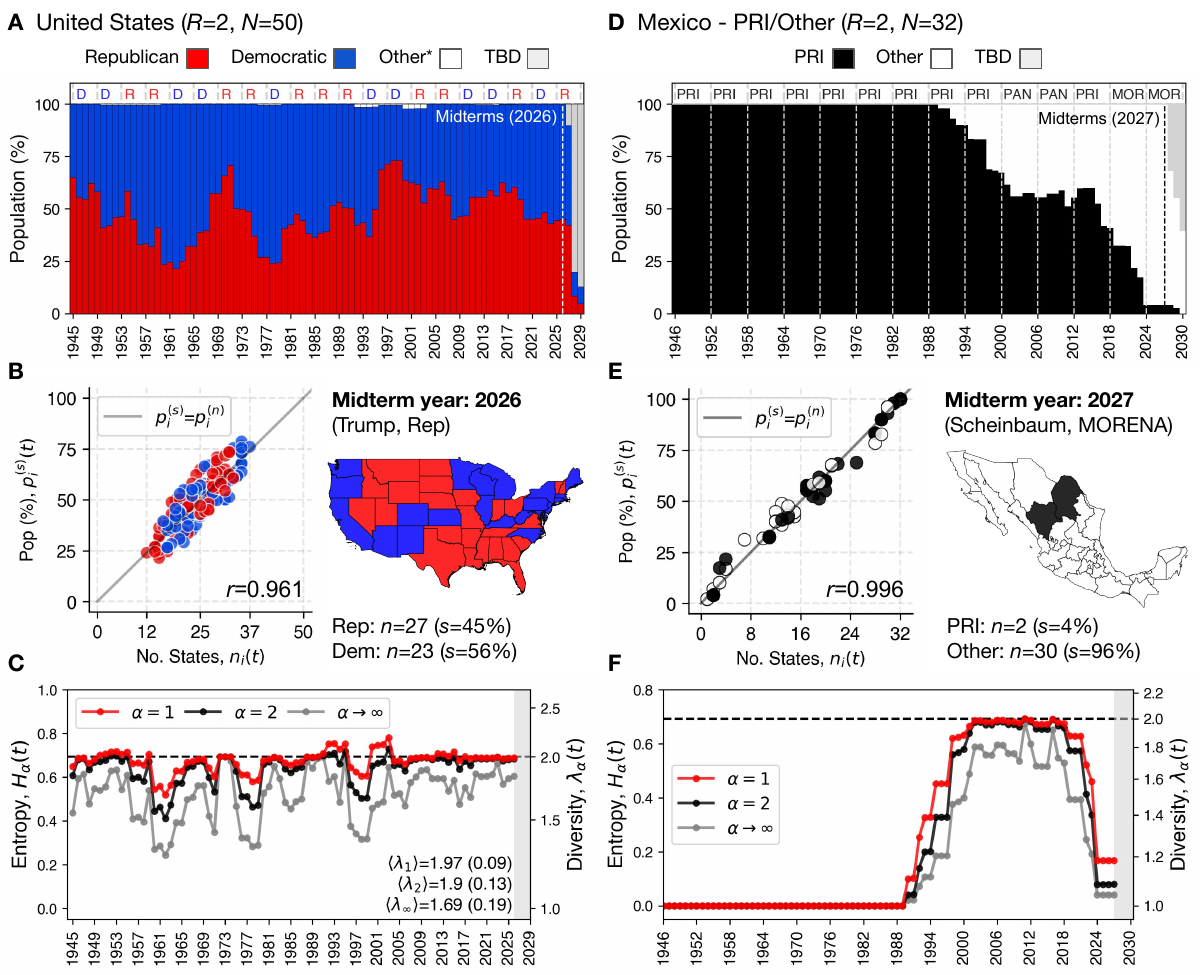}
\caption{\small \textbf{Entropy and diversity of two-party systems.} (A) Population share distribution in the United States. (B) Population share $p_i^{(s)}(t)$ against the number of states per party, $p_i^{(n)}(t)$. To the right, map of the midterms ($n$ is the number of states and $s$ the population share). (C) Entropy and diversity (right y-axis). The dotted line indicates the maximum theoretical values, $H=\log(2)$ or $\lambda=2$ (excursions above this value are due to rare independent candidates). (D)-(F): the same as in (A)-(C) but for Mexico's PRI versus the rest of the political parties grouped under the label `Other'.}
\label{fig:figA1}
\end{figure}

In the case of US there are $R=2$ parties, $N=50$ states and a varying total population $S(t)$ (currently around 350 million people). In particular, the citizens' preference is divided over the Republican and Democratic parties, see Fig. \ref{fig:figA1}A. The percentage of the population under Democratic/Republican local governments fluctuates around $50\%$. This is clearly seen by comparing the proportions of population share $p_i^{(s)}(t)$ against the territorial control $p_i^{(n)}(t)$, see Fig. \ref{fig:figA1}B. In 2026 (prior to midterm elections), the subnational landscape is partitioned: $n=27$ states with $s=45\%$ of the population for the Republicans, while $n=23$ states and $s=56\%$ of the population to the Democrats. Noteworthy, although most governors are from the Democratic or Republicans parties, in some rare occasions, there have been independent governors that had a negligible contributions to the political distributions, however, these are still observable in the entropy/diversity measures. 

The dynamical behavior of the entropy and diversity is shown in Fig. \ref{fig:figA1}C. The entropy, $H_\alpha(t)$, and diversity, $\lambda_\alpha(t)$, resemble those of a physical system in equilibrium near its maximum entropy $H_\alpha=\log 2$, and diversity, $\lambda_\alpha=2$. In particular, the temporal average of the diversity, $\langle\lambda_\alpha\rangle$, for $\alpha=1$ and $\alpha=2$, shows average values close to this maximum, indicating the highly competitive and balanced distribution of forces between Republicans and Democrats. Meanwhile, the average for $\alpha\to\infty$ tends to have the largest deviations as it represents the weight of the dominant party, nevertheless, it closely follows the other measures (see Fig. \ref{fig:figA1}C).

Another relevant simple example is created using Mexico's data. This case is that of a hypothetical two-party system with hegemonic PRI on one side and the rest of the political parties on the other. In this example, there are $R=2$ parties, $N=32$ states and a varying total population $S(t)$ (currently around 133 million people). Fig. \ref{fig:figA1}D displays the population share distribution and illustrates how the PRI went from a dominant to a minority party. For example, for the 2027 midterm elections (see Fig. \ref{fig:figA1}E), PRI arrives with only $n=2$ states, corresponding to $s=4\%$ of the population. In terms of entropy and diversity (see Fig. \ref{fig:figA1}F), this case exhibits dynamics that resemble an out-of-equilibrium system that transits from one configuration to the another. The entropy is zero for a very long period of time, then it increases to its maximum $H_\alpha=\log 2$ (for a relatively long period of time, also) and finally goes back again to a state of very low entropy. In this case all political power from PRI has been transferred to (or lost against) other parties.

{
\footnotesize
\bibliographystyle{apalike}
\bibliography{references}
}

{\small
\bigskip
\noindent\textbf{Acknowledgments.} JRNC thanks Issa Luna Pla and Karina Ansolabehere for comments and Alfredo A. López Rivas for help with data.

\medskip
\noindent\textbf{Funding Statement.} JRNC acknowledges support from Mexico's Ministry of Science, Humanities, Technology and Innovation (SECIHTI), under the program ``Estancias Posdoctorales por México 2023''.

\medskip
\noindent\textbf{Conflict of Interest.} The authors declare that the research was conducted in the absence of any commercial or financial relationships that could be construed as a potential conflict of interest.  

\medskip
\noindent\textbf{Data Availability.} The datasets created for this article are available in the following repository: \url{https://doi.org/10.6084/m9.figshare.32226312}

\medskip
\noindent\textbf{Ethical Standards.} The research complies with all ethical guidelines, including adherence to the legal requirements of the country where the study is conducted.  

\medskip
\noindent\textbf{Author Contributions.} JRNC and DB defined the theoretical framework for analysis. JRNC conducted the computational analysis. Both authors participated in the discussion and writing of the manuscript.

}


\end{document}